# Satellite-based high-resolution 3D reconstruction and forecasting of oceanic mesoscale eddies with a large autoregressive model

Bin Xu[1]†, Zhongbin Sun[3,4]†, Tianyou Lu[1,2], Jianing Zhang[3], Zezhi Shao[1], Chengqing Yu[1,2], Mingfang Miao[3], Wei Zhao[3,4,5], Yongjun Xu[1,2], Xueqi Cheng[1,2], Zhiwei Zhang[3,4,5]*, Fei Wang[1,2]*

[1]State Key Laboratory of AI Safety, Institute of Computing Technology, Chinese Academy of Sciences, Beijing 100190, China.

[2]University of Chinese Academy of Sciences, Beijing 100049, China.

[3]State Key Laboratory of Physical Oceanography/Key Laboratory of Ocean Observation and Information of Hainan Province, Sanya Oceanographic Institution, Ocean University of China, Qingdao/Sanya, China.

[4]Sanya Oceanographic Laboratory, Sanya, China.

[5]Laboratory for Ocean Dynamics and Climate, Qingdao Marine Science and Technology Center, Qingdao, China.

†These authors contributed equally to this work

*Corresponding authors. Email: Zhiwei Zhang, zzw330@ouc.edu.cn; Fei Wang, wangfei@ict.ac.cn

## Abstract

**Mesoscale eddies shape the ocean’s heat, carbon and nutrient budgets, yet the three-dimensional (3D) structures that drive these transports remain largely hidden beneath the surface. Satellites observe the ocean near-globally, but turning these surface measurements into predictive views of the subsurface remains a central challenge. Here we present GC-3DEddy, a large autoregressive framework that links satellite observations and location information to 3D eddy reconstruction and forecasting at 1/12° horizontal resolution. It reconstructs temperature and salinity, then predicts their evolution**

**for up to ten days without historical subsurface or reanalysis inputs at inference. In these evaluations, GC-3DEddy reduces reconstruction RMSE by up to 43.71% relative to the baseline and improves reconstruction accuracy in Argo-profile evaluations. For ten-day temperature forecasts, it consistently outperforms state-of-the-art forecasting baselines, with RMSE reductions reaching 34.6%. Predicted fields retain coherent, tilted eddy structures, and a qualitative case illustrates their evolution through eddy formation and dissipation. These results establish a route from routine satellite measurements to predictive views of the ocean’s hidden interior, opening opportunities for satellite-based studies of ocean variability, climate processes and marine ecosystems.**

# INTRODUCTION

Mesoscale eddies are rotating ocean structures, typically about 50–300 km across, that move heat, carbon, salt and nutrients through the ocean. Their three-dimensional (3D) temperature and salinity structure connects surface signatures to the subsurface processes that influence marine ecosystems and climate variability *(1, 2)*. Yet satellites see only the surface expression of an eddy, not how far it extends through the water column or how its interior evolves. Closing this observational gap is essential for understanding eddy dynamics and for predicting their effects below the surface.

Ocean forecasts have traditionally relied on ocean general circulation models, including HYCOM *(3)*, NEMO *(4)* and MOM *(5)*, which solve the governing equations of ocean circulation. Their predictive skill depends on the prescribed initial state and on simplified representations of unresolved processes. Resolving mesoscale eddies requires horizontal grids of about 10 km or finer, making global eddy-resolving simulations computationally demanding *(6, 7)*. The chaotic evolution of eddies further limits predictability, so producing timely, detailed 3D forecasts remains both scientifically and computationally challenging *(8)*.

Satellites provide near-global measurements of sea surface height, temperature, salinity and wind *(9, 10)*, but not temperature and salinity below the surface. Argo floats supply vertical profiles with uneven coverage *(11)*, while long-term moorings provide continuous records at only a small number of locations *(12)*. Reanalyses such as GLORYS12V1 *(13)* combine observations with numerical models to fill these gaps, providing 3D fields at 1/12° horizontal resolution. They are invaluable for training and evaluation, but remain costly to produce and constrained by the uneven distribution of subsurface observations *(14)*. Their assimilation errors can also propagate when reanalysis fields are used as forecast inputs. The key question is therefore whether abundant satellite observations can supply a useful 3D initial state without requiring historical subsurface fields at inference.

Machine learning offers a route to accelerate environmental prediction *(15–17)*. Existing approaches to eddy reconstruction *(18–21)* and forecasting *(22, 23)* have demonstrated the value of learning from ocean observations and simulations. However, reconstructing a coherent 3D eddy state from surface measurements and predicting its subsequent evolution within a single framework remains an open challenge. Such a framework would need to connect surface signatures to a spatially coherent temperature or salinity volume and then represent how that volume changes over successive days. Addressing both steps together offers an observation-driven route to fine-scale 3D eddy prediction, with the potential to reduce dependence on historical subsurface archives and broaden access to high-resolution ocean forecasting.

Here we present GC-3DEddy, a large autoregressive framework that unifies satellite-based 3D reconstruction and forecasting of eddy temperature and salinity at 1/12° horizontal resolution on localized 3° × 3° domains. At inference, GC-3DEddy uses satellite observations and location information to estimate the initial subsurface state, without historical subsurface or reanalysis sequences, and then predicts its evolution for up to ten days. We evaluate this reconstruction-to-forecast pathway against reanalysis and Argo profiles, test temperature and salinity forecasts at mooring sites, examine a qualitative case of eddy formation and dissipation, and analyse predictive skill and computational cost across six model sizes. Our results position satellite observations not only as measurements of the ocean surface, but also as a practical source of initial conditions for predicting the ocean’s hidden 3D eddy structure.

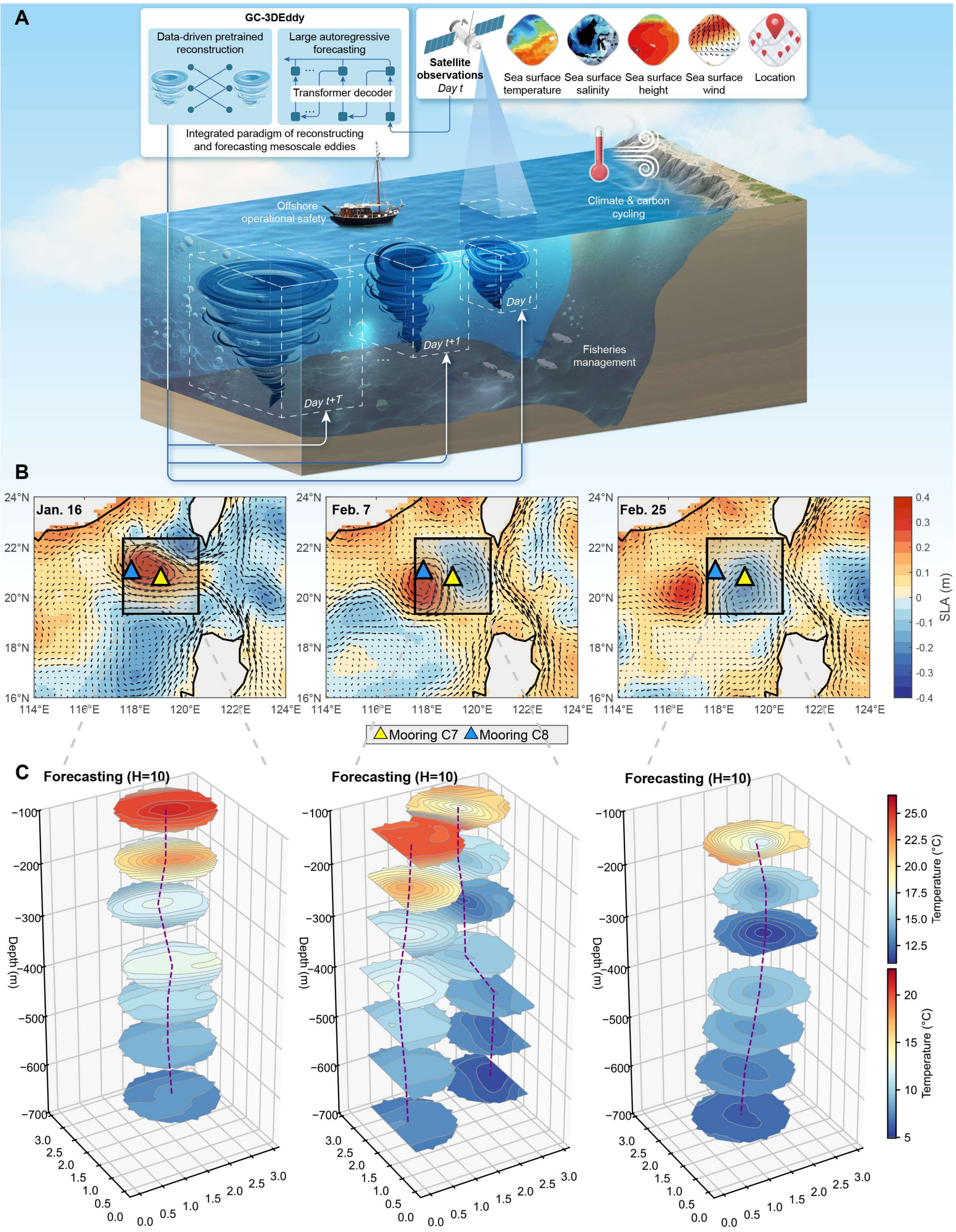

**Fig. 1. Schematic of GC-3DEddy’s architecture.** (**A**) GC-3DEddy ingests satellite observations and location information, then forecasts the 3D thermohaline structures of mesoscale eddies in an end-to-end manner. (**B**) A mesoscale eddy pair observed by moorings C7 and C8 deployed by Ocean University of China from December 2011 to March 2012. (**C**) Visualization of the forecasted (horizon = 10 days) 3D structures of the mesoscale eddy pair by GC-3DEddy. The model successfully forecasts the evolution of both eddies, maintaining structural coherence and capturing the detailed temperature profiles.

# RESULTS

## A unified framework for satellite-based 3D eddy prediction

GC-3DEddy is designed to convert satellite surface observations into 3D subsurface initial conditions and forecasts of their subsequent evolution. We first describe the shared reconstruction–forecasting framework, then evaluate each stage using reanalysis, Argo profiles and mooring observations. Finally, we examine a qualitative eddy generation–dissipation case and the relationship between model size, predictive skill and computational cost.

GC-3DEddy adapts the Visual Autoregressive (VAR) *(24)* paradigm to coarse-to-fine prediction of 3D eddy structure. A Transformer decoder *(25)* generates multi-scale token maps in the latent space of a pretrained Vector Quantized-Variational Autoencoder (VQVAE) *(26)*. Conditioned on coarser scales and previous time steps, the decoder predicts token maps that the VQVAE decodes into 3D temperature or salinity fields. As shown in **Fig. 1**A, the model uses satellite observations (SSH, SST, SSS and SSW) and location information on localized $3^\circ \times 3^\circ$ domains. The same framework reconstructs the initial subsurface state and generates multi-day forecasts without historical subsurface data at inference.

Formally, GC-3DEddy models the conditional distribution $\mathrm{P}(Z_t \mid Z_{<t}, S_1)$ of the future 3D eddy state $Z_t$ given previous states $Z_{<t}$ and satellite observations $S_1$. The joint distribution of the forecast states $Z_{1:T}$ over a T-day horizon is:

$$\mathrm{P}(Z_{1:T}|S_1) = \prod_{t=1}^{T} P(Z_t \mid Z_{<t}, S_1) \tag{1}$$

$Z_1$ is reconstructed directly from satellite observations $S_1$; consequently, $Z_{<1}$ is empty. Subsequent states are generated within the same autoregressive framework.

**Fig. 1**, B and C, illustrates this reconstruction-to-forecast pathway for a mesoscale eddy pair observed at moorings C7 (119.035°E, 20.8475°N) and C8 (117.8678°E,

21.1113°N), deployed by the Ocean University of China *(27)*. In this example, GC-3DEddy reproduces the 10-day evolution of the anticyclonic eddy (AE) and cyclonic eddy (CE) at C7, including their propagation and structural development. Because AEs frequently tilt westward and poleward between 300 dbar and the sea surface, whereas CEs frequently tilt westward and equatorward *(28)*, we also examine the reconstructed and forecast 3D structures at C8 (Fig. S1). The predictions at the two moorings retain coherent tilted features, providing a structural assessment beyond pointwise error metrics.

Previous studies have used deep neural networks to infer subsurface properties from surface observations *(19–21)*. We use 3D-EddyNet *(18)* as an established reconstruction baseline. It combines a convolutional block attention module (CBAM) with a prior-knowledge branch that embeds physical descriptors of mesoscale eddies derived from satellite measurements and Argo profiles. We evaluate both methods using the same satellite inputs and test samples.

For temperature forecasting, we compare GC-3DEddy with XiHe *(22)* and WenHai *(23)*, two AI-based Global Ocean Forecasting Systems (GOFS). XiHe uses a hierarchical Transformer to represent spatial and temporal dependencies in global ocean fields at 1/12° resolution. WenHai additionally incorporates atmospheric forcing to represent air–sea interactions and mesoscale eddy variability.

We use GLO12v4 *(29, 30)* as the salinity-forecasting benchmark. The Operational Mercator global ocean analysis and forecast system used here provides daily-updated 10-day forecasts from a NEMO3.6 configuration at 1/12° horizontal resolution with 50 vertical levels. It assimilates a wide range of ocean observations using a reduced-order Kalman filter, providing an operational reference for the salinity comparisons.

Evaluation combines a primary study area with mooring sites in several ocean basins. Reanalysis fields, Argo profiles and in situ mooring measurements provide complementary evaluation references. We quantify performance using root-mean-square error (RMSE) and correlation coefficient (CC), as defined in the Supplementary Materials.

## Skillful reconstruction of mesoscale eddy thermohaline structures

We first evaluate 3D reconstruction against GLORYS12V1 and Argo profiles in the primary study area (**Fig. 2**A), spanning the South China Sea and northwestern Pacific Ocean (0°–30°N, 100°–150°E). The Kuroshio Current and frequent mesoscale eddy activity *(31, 32)* make this region a stringent test of reconstruction across dynamical regimes. GLORYS12V1 samples are divided into training, validation and testing subsets at a 9:0.5:0.5 ratio, with no evaluation profile included in training. The test subset contains 10,979 subsurface samples. A further 1,056 quality-controlled *(18)* Argo profiles provide in situ evaluation; **Fig. 2**B shows the proportions of AEs, CEs and non-eddy regions in the test samples.

GC-3DEddy reduces reconstruction error for both temperature and salinity on the GLORYS12V1 test set (**Fig. 2**C). Temperature RMSE decreases from 0.5102°C for 3D-EddyNet to 0.2872°C, a 43.71% reduction, while CC increases by 0.0091 to 0.9992. Salinity RMSE decreases from 0.1251 to 0.0819 psu (34.53%), with CC increasing by 0.0154 to 0.9836. The improvement persists against Argo profiles (**Fig. 2**D): temperature RMSE decreases from 0.6602 to 0.6112°C (7.42%) and salinity RMSE from 0.0972 to 0.0815 psu (16.15%). The corresponding CC increases are 0.0007 and 0.0168. These results show lower reconstruction errors across both reanalysis and in situ references.

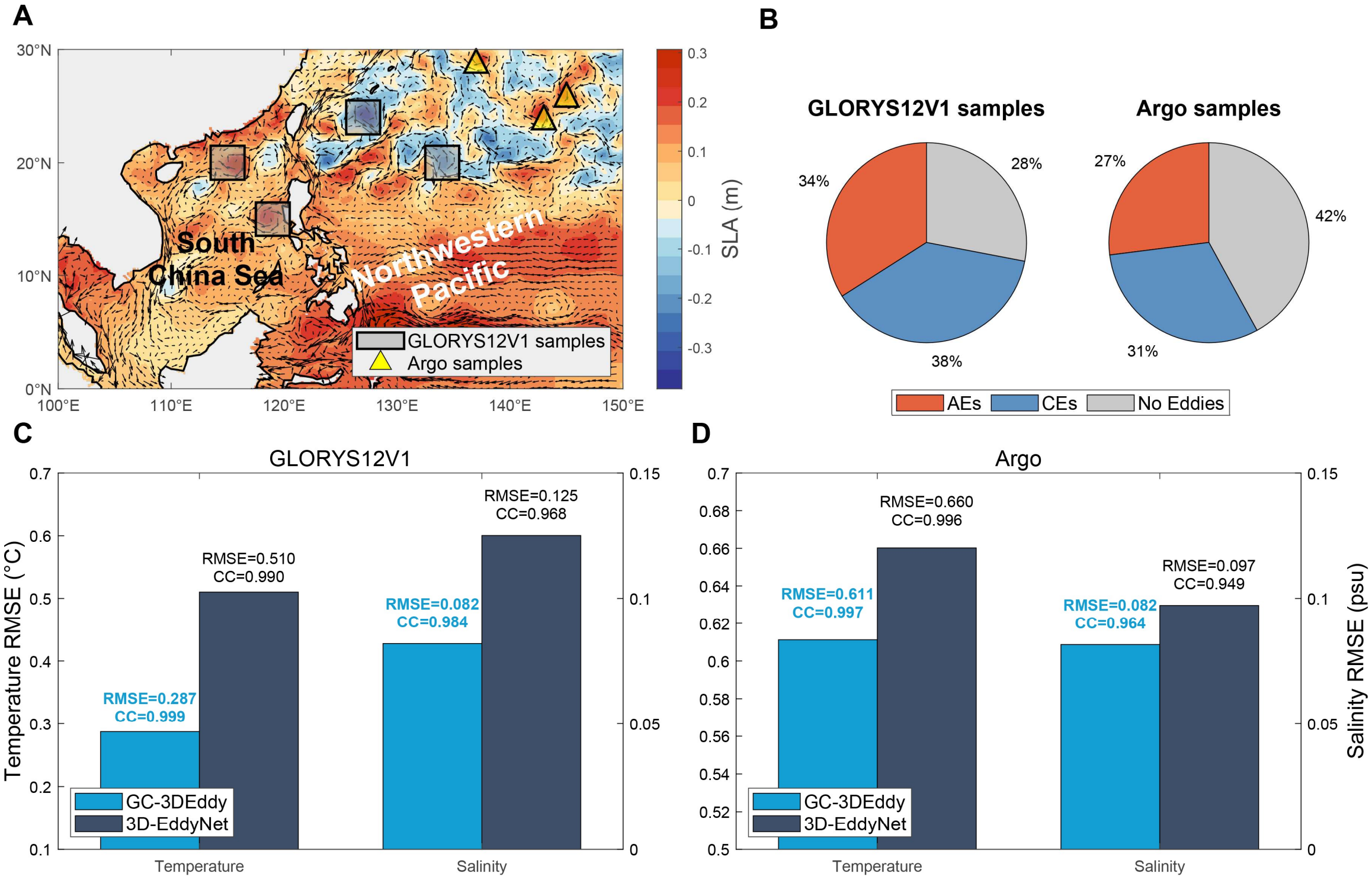

**Fig. 2. Comparative reconstruction performance of GC-3DEddy and 3D-EddyNet.** (**A**) The primary study area spans the South China Sea and northwestern Pacific Ocean. For training and testing, GC-3DEddy samples the GLORYS12V1 reanalysis within this domain, while Argo profiles serve as in situ evaluation data. (**B**) Proportions of AEs, CEs, and non-eddy regions within the GLORYS12V1 test subset and Argo profiles. The visualization highlights that the proportions of these three categories are nearly balanced in the test data. (**C** and **D**) Comparison of RMSE and CC for temperature and salinity reconstruction between GC-3DEddy and 3D-EddyNet, evaluated on the GLORYS12V1 test subset and Argo profiles, respectively. We reproduce 3D-EddyNet using the same satellite observations with a spatial resolution of $3^\circ \times 3^\circ$ as inputs. Its $1D_{Phy} + 2D_{CBAM}(21 \times 21)$ structure is applied to test datasets containing AEs and CEs, and its $2D_{CBAM}(21 \times 21)$ structure is used for datasets without eddies.

The consistent improvement across reanalysis and Argo references supports the use of these reconstructions as satellite-initialized 3D states for subsequent forecasts.

## Satellite-derived initial states improve temperature forecasts

Continuous temperature measurements at moorings C7 and C8 (**Fig. 1**B) provide an in situ test of multi-day forecasting where Argo profiles are spatially sparse. We evaluate forecasts of the eddy pair observed at these moorings from December 2011 to March 2012. Across five- and ten-day horizons, GC-3DEddy yields lower errors than XiHe and WenHai, both of which use historical subsurface fields as inputs.

As shown in **Fig. 3**, GC-3DEddy achieves the lowest RMSE at both moorings and both horizons under these evaluation settings. At C7, its five-day RMSE is 0.498°C, 29.7% lower than XiHe (0.708°C) and 36.9% lower than WenHai (0.789°C). At ten days, GC-3DEddy retains an RMSE of 0.548°C, compared with 0.681°C and 0.838°C for XiHe and WenHai. At C8, the corresponding GC-3DEddy RMSEs are 0.490°C and 0.523°C. These values are 25.3% and 18.5% lower than XiHe, and 19.5% and 17.5% lower than WenHai, for the five- and ten-day horizons, respectively. The largest differences occur during transitions between the AE and CE, when GC-3DEddy more closely follows the observed temperature variations. One possible contributor is its use of satellite observations to estimate the subsurface state directly, rather than ingesting historical reanalysis fields that contain systematic low biases in these cases.

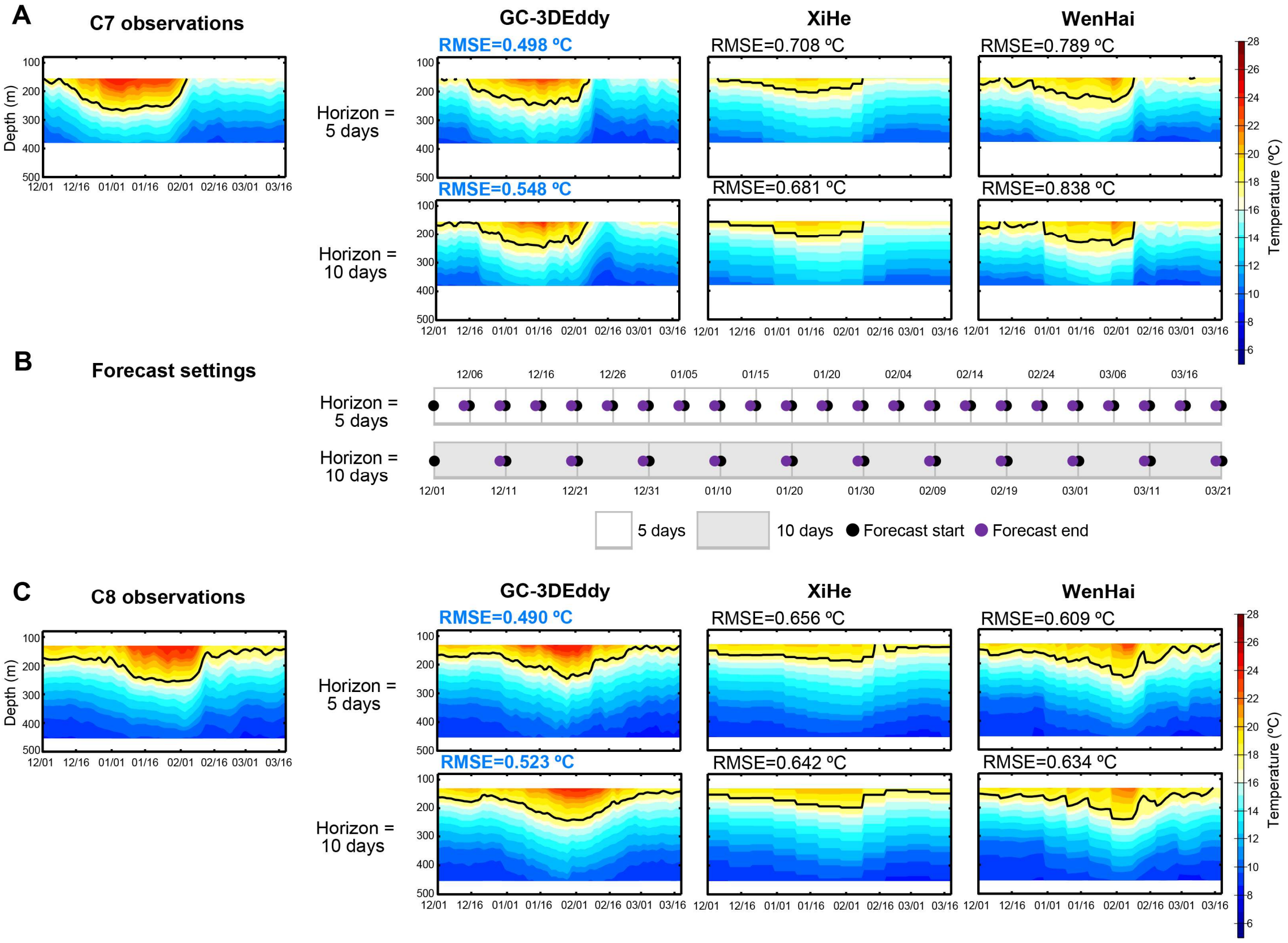

**Fig. 3. Comparison of GC-3DEddy forecasts for the mesoscale eddy pair with XiHe and WenHai.** (**A** and **C**) Observations at moorings C7 and C8, respectively, along with the forecasts by GC-3DEddy, XiHe, and WenHai. The black dashed lines denote the 18°C isotherms. (**B**) Forecast settings for multiple forecasts with five-day and 10-day horizons across all models. GC-3DEddy generates the forecasts through its autoregressive Transformer and VQVAE in an end-to-end manner. For the five- and 10-day horizons, we use the respective open-source XiHe models and apply the open-source WenHai model iteratively using daily-tendency calculations.

We further compare five-day forecast errors at C7 and C8 (**Fig. 4**), with GLORYS12V1 included for reference. In these cases, the AI-based forecasts tend to underestimate observed temperatures, consistent with the low bias in GLORYS12V1. The reanalysis temperature RMSEs are 0.725°C at C7 and 0.568°C at C8, indicating substantial errors in this dynamically active eddy pair. These biases may propagate when reanalysis fields are supplied as historical subsurface inputs to XiHe and WenHai. GC-3DEddy, by contrast, follows the observed temperature anomalies more closely in both cases, although this comparison does not by itself isolate the cause of the improvement.

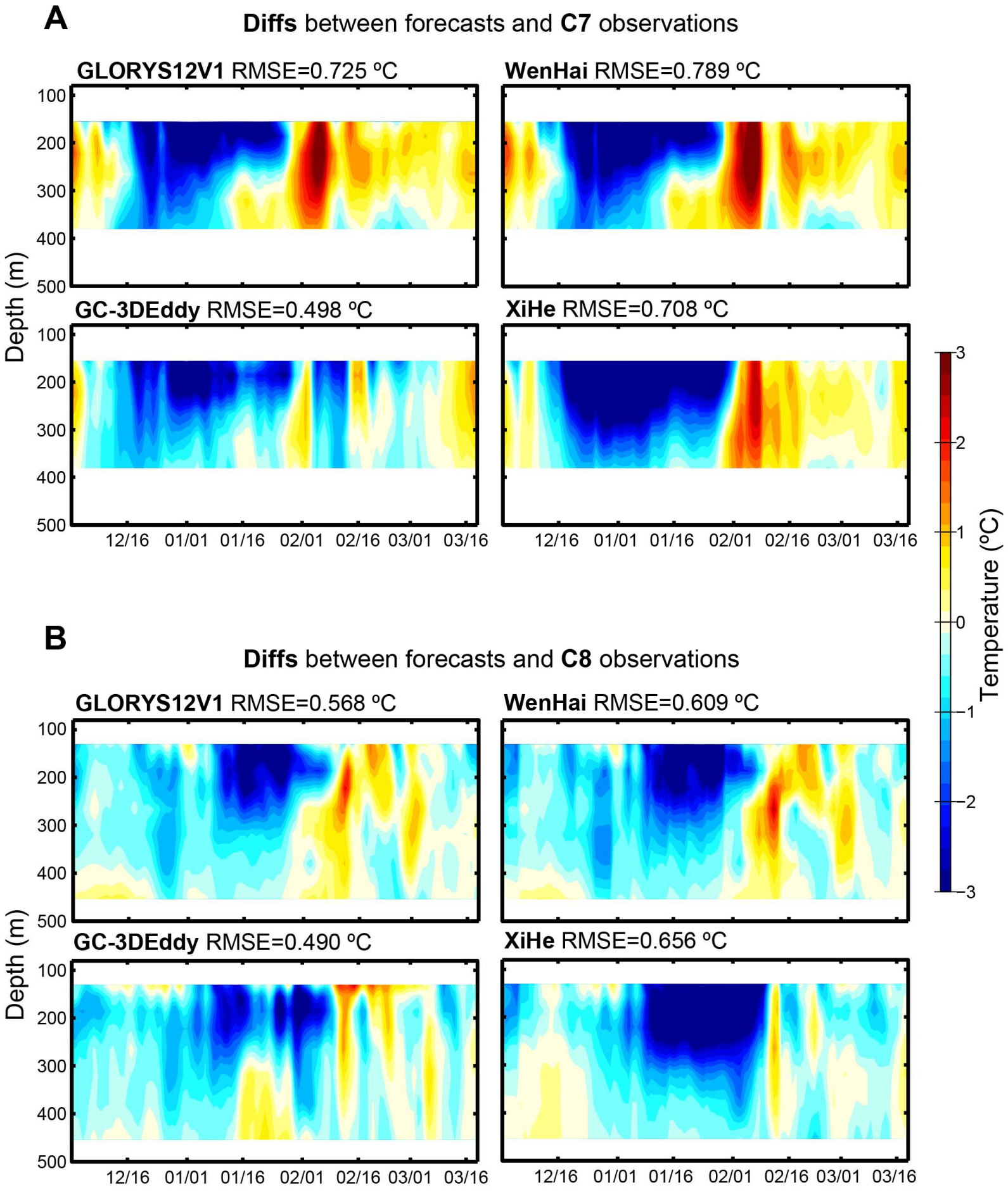

**Fig. 4. Visualization of forecasting differences at moorings C7 and C8.** (**A** and **B**) Differences between the forecasts by GC-3DEddy, WenHai, and XiHe and the observations at moorings C7 and C8, respectively, over a five-day forecast horizon. The GLORYS12V1 reanalysis is also included for comparison. Blue areas indicate regions where model predictions are lower than observed values.

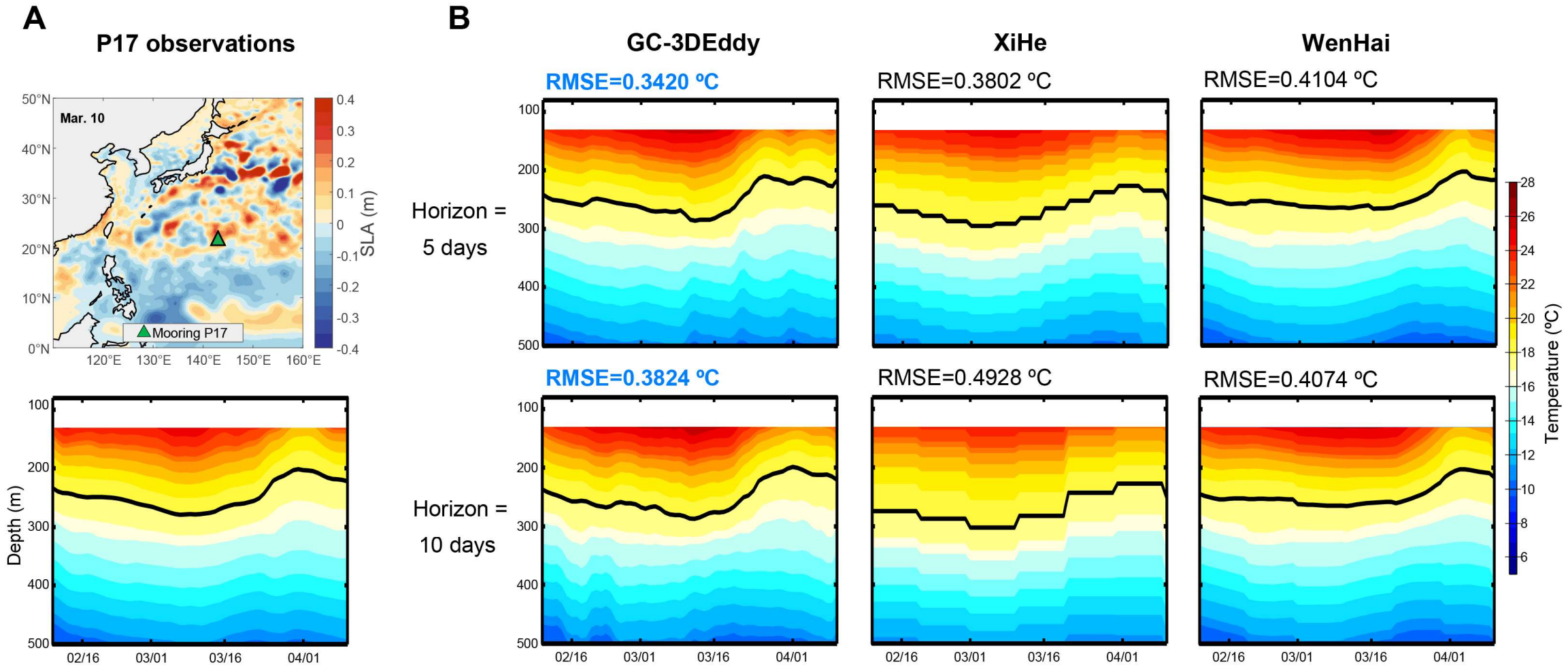

**Fig. 5. Forecasting performance at mooring P17.** (**A**) Location of mooring P17 in the northwestern Pacific Ocean at 143°E, 22°N. The lower panel shows the observed temperature time series at selected depths from February 1, 2016, to April 15, 2016. During this period, an AE is present in the vicinity of mooring P17. (**B**) Comparison of forecast results over five-day and 10-day forecast horizons for GC-3DEddy, XiHe, and WenHai at mooring P17. The forecast settings are consistent with those used at moorings C7 and C8. The black dashed lines denote the 18°C isotherms.

Evaluation at mooring P17 (143°E, 22°N) tests whether the temperature-forecast improvements extend to the Subtropical Countercurrent region of the northwestern Pacific *(33, 34)*. From 1 February to 15 April 2016, P17 recorded the evolution of a mesoscale eddy. Over both five- and ten-day horizons (**Fig. 5**), GC-3DEddy again achieves the lowest RMSE among the three models and follows the observed temporal evolution more closely than XiHe and WenHai. This additional mooring supports the C7/C8 findings in a different dynamical setting.

These results support temperature forecasting across the three evaluated moorings, although the conclusions remain specific to the locations and periods assessed here.

## Salinity forecasting across three ocean basins

We next evaluate salinity forecasts against fixed-location mooring records outside the primary study area.

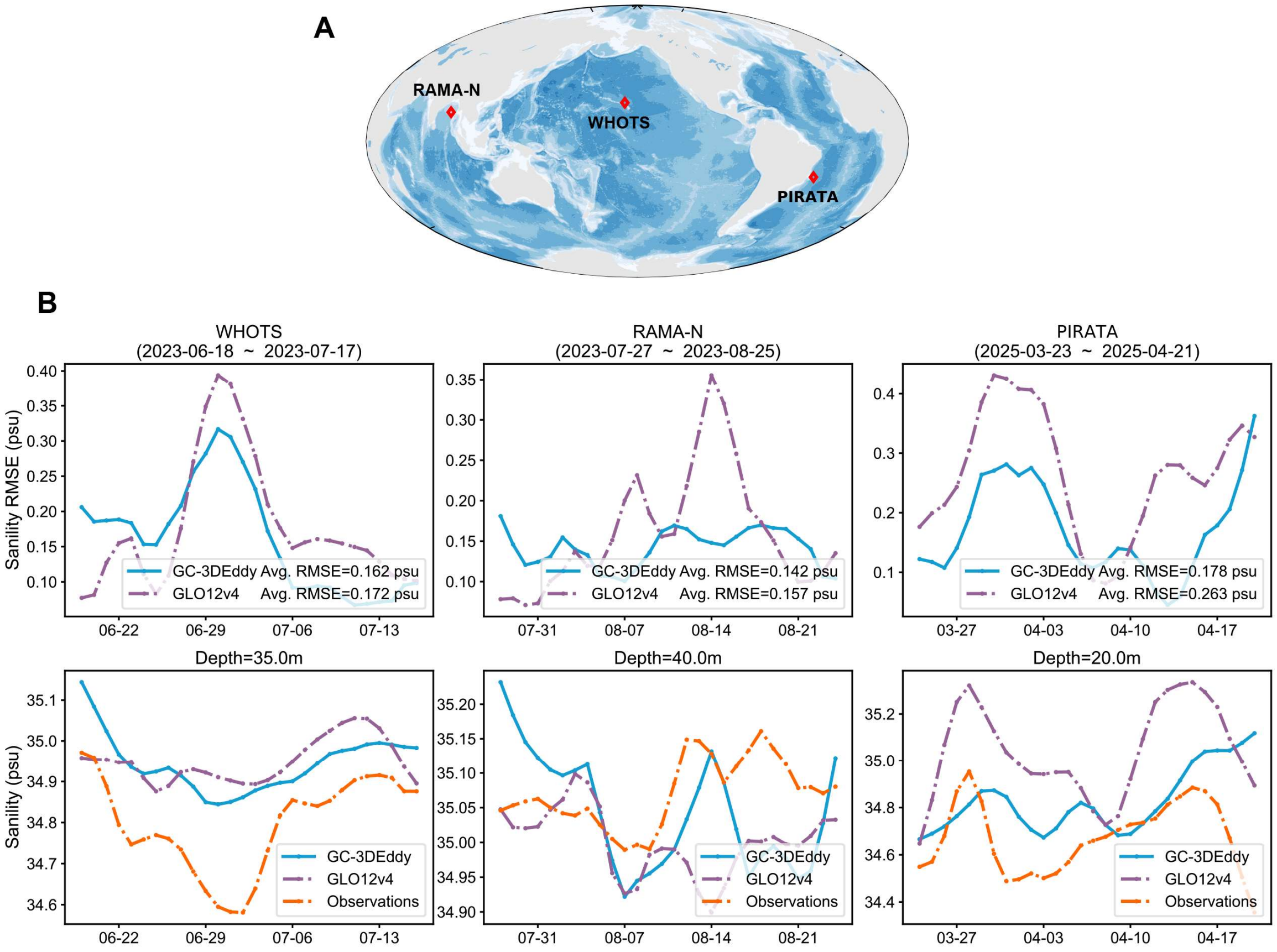

**Fig. 6. Comparison of GC-3DEddy forecasts with GLO12v4.** (**A**) Locations of the three mooring sites in different basins: WHOTS, RAMA-N and PIRATA. (**B**) RMSE comparisons for salinity forecasts between GC-3DEddy and GLO12v4 at WHOTS, RAMA-N, and PIRATA. The evaluation utilizes in situ observations from June–July 2023, July–August 2023, and March–April 2025, respectively. The figures also display predicted and observed salinity time series at selected depths.

We evaluate three moorings in the Pacific, Indian and Atlantic Oceans (**Fig. 6**A): the Woods Hole Oceanographic Institution Hawaii Ocean Timeseries Site (WHOTS), the Research Moored Array for African–Asian–Australian Monsoon Analysis and Prediction–North (RAMA-N), and the Prediction and Research Moored Array in the Tropical Atlantic (PIRATA). Their high-quality measurements *(35)* enable comparison with operational GLO12v4 salinity forecasts in regions of pronounced mesoscale eddy activity.

Over the ten-day horizon (**Fig. 6**B), GC-3DEddy achieves lower average RMSE than GLO12v4 at all three sites. The GC-3DEddy values are 0.162 psu at WHOTS, 0.142 psu at RAMA-N and 0.178 psu at PIRATA, compared with 0.172, 0.157 and 0.263 psu for GLO12v4, respectively. Observed and predicted time series at selected depths further show that GC-3DEddy follows the salinity evolution recorded at these moorings.

Together, these cases support multi-basin salinity forecasting with a short training record, while the conclusions remain specific to the evaluated sites and periods.

## Predicted structures illustrate eddy formation and dissipation

Eddy generation and dissipation involve transient, interacting physical processes and are therefore difficult to predict. Because eddies evolve over lifetimes of weeks to months, these transitions provide a demanding test of whether forecasts represent structural evolution rather than only persistence.

We examine a qualitative case involving a pair of interacting mesoscale eddies observed at 136°E, 22°N in January 2015. One eddy begins dissipating around 10 January as a new eddy develops to its northwest. By 23 January, the eddies are adjacent; by 30 January, the new eddy has formed and the older eddy has dissipated. Each ten-day forecast is initialized from a satellite-based reconstruction of the subsurface state, allowing us to inspect the predicted structural evolution without historical subsurface inputs.

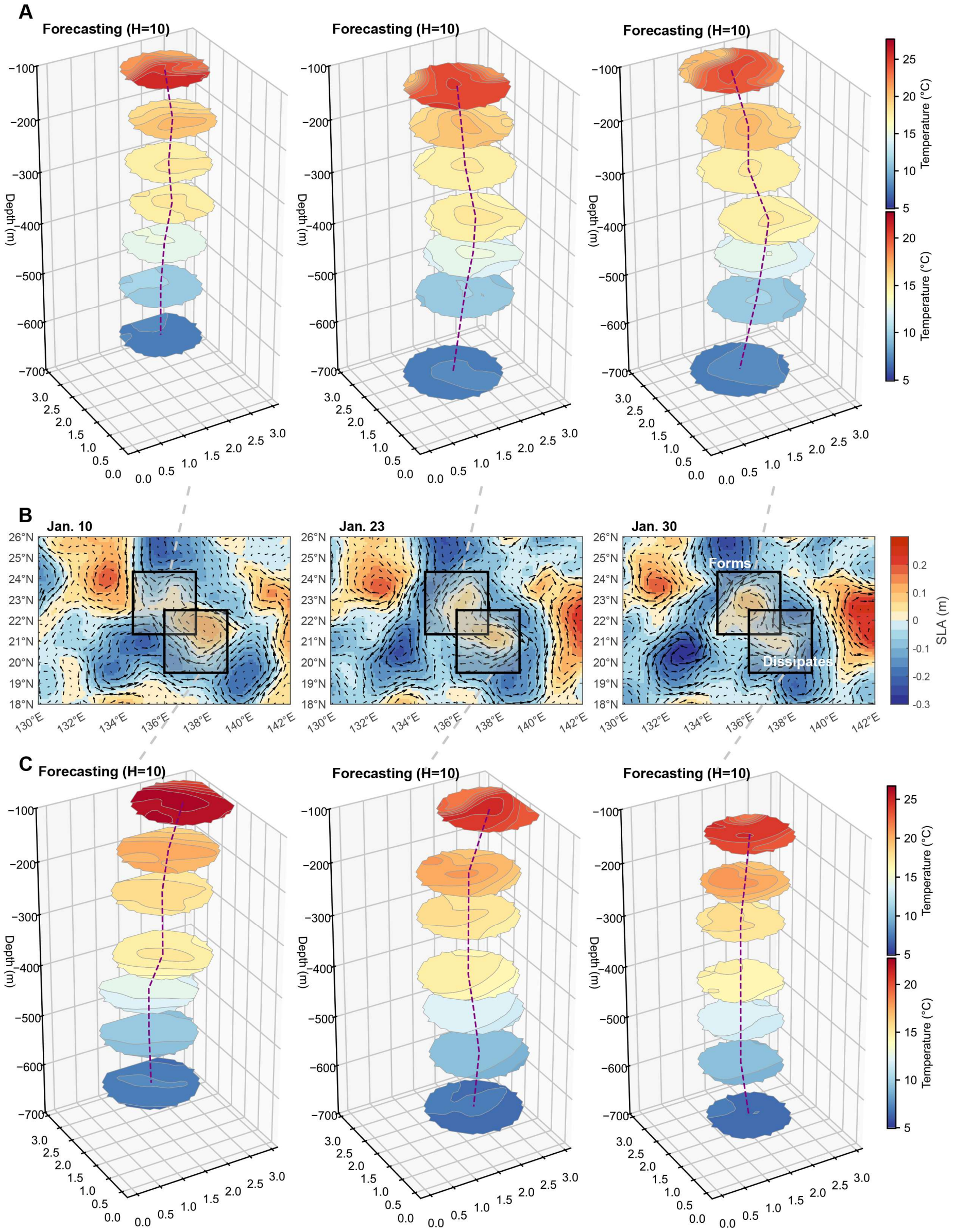

**Fig. 7. GC-3DEddy prediction of mesoscale eddy generation and dissipation.** (**A**) Prediction of the new eddy’s formation and evolution. The visualization shows the forecast eddy structures during formation and development over a 10-day forecast horizon. (**B**) Visualization of the locations of the two eddies, providing context for the spatial relationship and dynamic changes between the dissipating and forming eddies. (**C**) Prediction of the old eddy’s dissipation. The visualization shows the forecast eddy structures during decay and dissipation over a 10-day forecast horizon.

In this case, GC-3DEddy produces coherent ten-day forecasts of both eddies’ structural evolution (**Fig. 7**). The predictions illustrate the formation of the new eddy alongside dissipation of the older one. As a single qualitative example, this result demonstrates the model’s capacity to represent such transitions but does not establish general skill across eddy life-cycle events.

## Predictive skill and computational cost vary systematically with model size

Six configurations from ten million to one billion parameters reveal how model size affects predictive skill and computational cost. We use scaling laws *(36)* in large language models as an analogy for interpreting the observed trends. **Fig. 8**, A and B, show power-law relationships between model size $N$ and test loss $L$, and between $N$ and token error rate $R$ during reconstruction training. Similar trends occur for forecasting (**Fig. 8**, C and D), with both $L$ and $R$ decreasing smoothly as model size increases. Pearson correlation coefficients near 1.0 indicate strong linear relationships in logarithmic space.

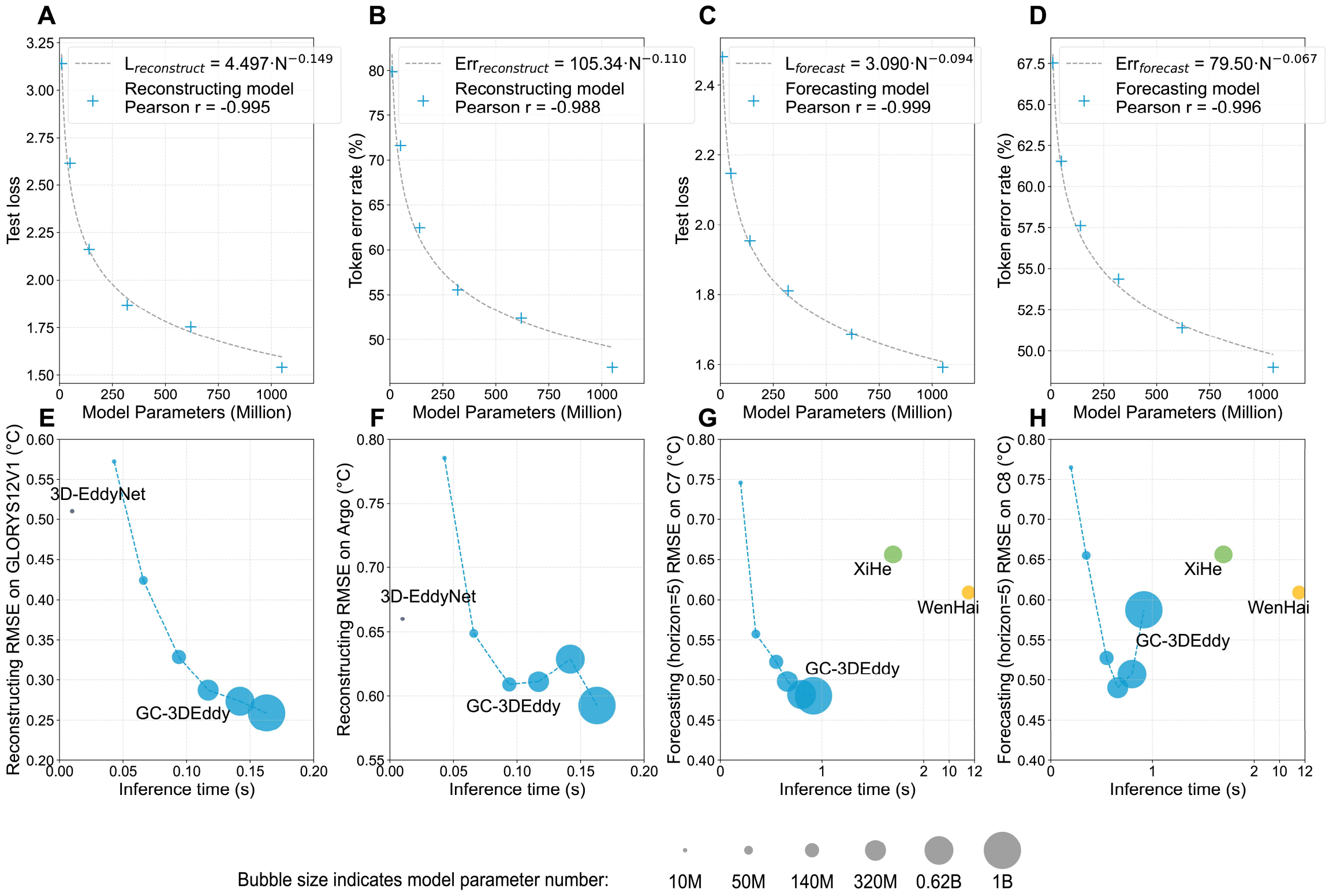

**Fig. 8. Scaling laws with GC-3DEddy Transformer size.** (**A** and **B**) Power-law relationships between model size $N$ and test loss $L$ (**A**) and token error rate $R$ (**B**) in the reconstruction training. (**C** and **D**) Similar power-law relationships in the forecast training. (**E** and **F**) Comparison of reconstruction performance for GC-3DEddy models with six

different parameter sizes against 3D-EddyNet. (G and H) Comparison of forecasting performance for GC-3DEddy models with varying sizes against XiHe and WenHai. All model inference times were measured using a single NVIDIA A100 GPU.

For reconstruction (**Fig. 8**, E and F), RMSE generally decreases as GC-3DEddy model size increases, and all six configurations outperform 3D-EddyNet. Inference is slower than for the DNN-based baseline, but all GC-3DEddy variants complete inference within 200 ms on the measured hardware.

For forecasting (**Fig. 8**, G and H), GC-3DEddy achieves lower RMSE than XiHe and WenHai, with inference times measured on a single NVIDIA A100 GPU. The trend is not uniform at every site: at C8, near the eddy periphery, RMSE increases for the 0.6B and 1B configurations. This behavior may reflect overfitting in edge-dominated environments where eddy signatures are weaker and more variable.

Model scale therefore presents a trade-off rather than a universal improvement: larger models generally reduce error but require more computation, and individual sites can show saturation or degradation. These results motivate selecting model capacity according to both predictive performance and computational budget.

# DISCUSSION

Our findings support a broader role for satellite observations in ocean prediction: rather than serving only as measurements of the surface, they can provide useful constraints on the hidden 3D eddy state and its subsequent evolution. GC-3DEddy implements this idea by reconstructing temperature and salinity from satellite observations and location information, then generating ten-day forecasts without historical subsurface or reanalysis inputs at inference. The evidence spans reanalysis and Argo evaluations, temperature forecasts at three moorings and salinity forecasts in three ocean basins. Under these evaluation settings, reconstruction RMSE decreases by up to 43.71% relative to 3D-EddyNet, and ten-day temperature-forecast RMSE decreases by 17.5–34.6% at C7 and C8 relative to XiHe and WenHai. The qualitative life-cycle case and model-size analysis add structural and computational context to these error reductions.

Three connected capabilities support this reconstruction-to-forecast pathway. First, the pretrained VQVAE represents a full $3^\circ \times 3^\circ \times 25$-layer temperature or salinity volume, preserving spatially coherent eddy features in a compact latent space. Second, satellite observations provide an estimate of the initial 3D state, linking surface remote sensing directly to subsurface prediction. Third, the autoregressive Transformer represents successive scales and forecast days within a shared framework. Together, these capabilities offer a unified alternative to treating reconstruction and each forecast lead time as separate prediction problems; the present experiments, however, do not isolate their individual causal contributions.

These findings also define clear directions for further work. The resolution of the satellite inputs and training reanalysis limits the represented scales, leaving submesoscale and sub-daily processes unresolved; higher-resolution observations are therefore a natural next step. The absence of explicit physical constraints may reduce reliability under extreme or unusual conditions, motivating the incorporation of physical priors. Finally, the generation–dissipation analysis is a single qualitative case, and the mooring evaluations cover specific locations and periods. Independent events and observing systems are needed to establish robustness across the full diversity of eddy regimes.

GC-3DEddy nevertheless establishes a route from routine satellite measurements to predictive views of the ocean’s hidden interior. Its contribution to high-resolution ocean model development is to initialize and forecast fine-scale 3D eddy structures from satellite observations and location information, rather than historical subsurface inputs at inference. This observation-driven approach could complement numerical ocean monitoring and forecasting systems and, with broader validation, support studies of ocean heat and carbon transport, marine ecosystems and eddy variability. The central advance is thus not only improved predictive accuracy, but also a more direct connection between what satellites observe and what ocean prediction seeks to know below the surface.

# MATERIALS AND METHODS

GC-3DEddy combines a pretrained multi-scale VQVAE with an autoregressive Transformer decoder (**Fig. 9**). The VQVAE maps 3D temperature or salinity fields to discrete token maps and decodes predicted tokens back into 3D fields. The Transformer learns the coarse-to-fine and temporal evolution of these token maps, enabling both reconstruction and forecasting within one framework.

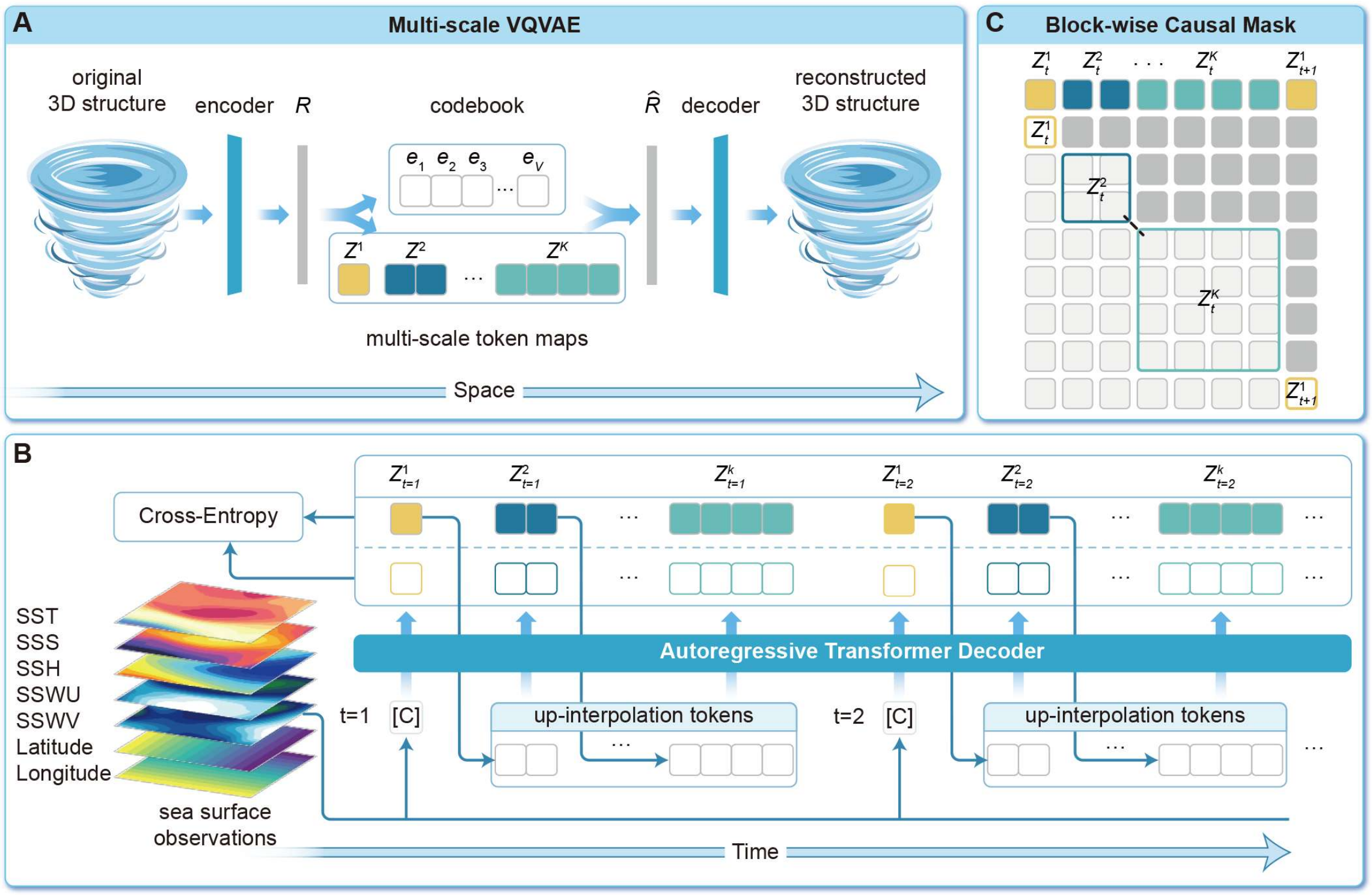

**Fig. 9. Architecture of GC-3DEddy.** (**A**) The Multi-scale VQVAE compresses the 3D thermohaline structures of ocean eddies into a set of discrete token maps across multiple scales. This process involves feature extraction, multi-scale quantization, and residual design to preserve spatial locality and enhance reconstruction accuracy. (**B**) The autoregressive transformer decoder reconstructs and forecasts the 3D thermohaline structures by decoding the multi-scale token maps. It generates finer scales progressively, conditioned on coarser scales and previous time steps, leveraging the block-wise causal mask to maintain coherence and accuracy. (**C**) The block-wise causal mask ensures the autoregressive nature of the model by restricting each scale of token maps to attend only to previously predicted scales and the current scale being decoded. This causal masking preserves temporal dependencies and enables efficient sequential prediction.

## Datasets and study domains

Training pairs multi-source satellite observations with GLORYS12V1 3D temperature or salinity targets. Each target has 1/12° horizontal resolution and 25 vertical levels from the sea surface to 902.33 m. GLORYS12V1 assimilates satellite and in situ measurements into NEMO to provide a dynamically consistent ocean state. The satellite inputs comprise SSH, SST, SSS and SSW observations covering 2010–2021 over the study area. SSW includes the zonal and meridional components (SSWU and SSWV), and latitude and longitude are supplied as location information. Table S1 summarizes these datasets.

## Multi-scale VQVAE pretraining

During the first training stage, we pretrain a multi-scale VQVAE using 3D temperature and salinity fields derived from GLORYS12V1. Following VAR, we adapt the VQVAE architecture from Taming Transformers *(37)* to compress and reconstruct 3D eddy fields through multi-scale token maps $Z_t = \{Z_t^k\}_{k=1}^{K}$, where $\mathrm{K}$ is the number of scales.

## Autoregressive forecasting with a block-wise causal mask

During the second training stage, the autoregressive Transformer predicts the multi-scale token maps. For each day, a convolutional neural network encodes the satellite observations and location information into condition tokens. These tokens guide the Transformer, and the pretrained VQVAE decoder converts the predicted token maps into 3D temperature or salinity fields.

Prediction begins with the coarsest quantized token map and proceeds to progressively finer scales. A block-wise causal mask allows each scale to attend to previously predicted scales and the current scale being decoded. This ordering supports coarse-to-fine generation while preserving the autoregressive dependency across forecast days.

Let $Z_t^{(k)}$ denote the token map at scale $k$ on day $t$, where $t \in [1, T]$ and $T$ is the forecast horizon. We write the autoregressive likelihood as:

$$\mathrm{P}\left(Z_1^{(1:K)}, Z_2^{(1:K)}, \ldots, Z_T^{(1:K)} \middle| S_1\right) = \prod_{t=1}^{T} \prod_{k=1}^{K} P\left(Z_t^{(k)} \middle| Z_1^{(1:K)}, Z_2^{(1:K)}, \ldots, Z_t^{(1:k-1)}, S_1\right). \quad (2)$$

The Transformer generates the tokens within each scale $Z_t^{(k)}$ in parallel, conditioned on previously predicted scales and days. For token map $Z_t^{(k)}$, the block-wise causal mask permits attention to scales $Z_t^{(1:k)}$ on day $\mathrm{t}$ and to all preceding token maps $Z_{1:t-1}^{(1:K)}$.

### Training and optimization

We optimize the autoregressive Transformer using cross-entropy loss between predicted and target tokens derived from paired satellite observations and GLORYS12V1 3D fields.

The loss is:

$$\mathcal{L}_{\mathcal{AR}} = -\frac{1}{TK}\sum_{t=1}^{T}\sum_{k=1}^{K} logP\left(Z_t^{(k)}\middle|Z_1^{(1:K)}, Z_2^{(1:K)}, \ldots, Z_t^{(1:k-1)}, S_1\right). \tag{3}$$

We use AdamW *(38)* with a learning-rate schedule to stabilize optimization.

### Evaluation and reproducibility

The Supplementary Materials provide additional architecture, preprocessing, and training details. Unless otherwise indicated, the GC-3DEddy results in Figs. 1–7 use the 1B-parameter configuration. The public baseline implementations are available at https://github.com/Ocean-Intelligent-Forecasting/XiHe-GlobalOceanForecasting for XiHe and https://github.com/Cuiyingzhe/WenHai for WenHai. All model inference times reported in Fig. 8 were measured using a single NVIDIA A100 GPU.

# Acknowledgments

**Funding:** National Natural Science Foundation of China grants 62372430, 42222601 and 42494881. Youth Innovation Promotion Association of the Chinese Academy of Sciences grant 2023112.

**Author contributions:** Conceptualization: B.X., J.Z., Z.Z., Z.S., Z.Sh. and C.Y. Data curation: B.X., T.L. and J.Z. Project administration: F.W., Z.Z., Y.X., X.C. and W.Z. Methodology: B.X. Software: B.X. Investigation: B.X., T.L., J.Z. and Z.S. Writing – original draft: B.X. Writing – review & editing: F.W., Z.Z., Z.S. and M.M.

**Competing interests:** The authors declare they have no competing interests.

**Data, code, and materials availability:** The datasets used in this study are publicly available. We use the GLORYS12V1 reanalysis (https://doi.org/10.48670/moi-00021), GLO12v4 analysis and forecast (https://doi.org/10.48670/moi-00016), SSH (https://doi.org/10.48670/moi-00148), SSS (https://doi.org/10.48670/moi-00051), and SST (https://doi.org/10.48670/moi-00168) provided by Mercator Océan and the E.U. Copernicus Marine Service. ERA5 reanalysis data (https://doi.org/10.24381/cds.adbb2d47) are obtained from ECMWF. Argo data are collected and made freely available by the International Argo Program and its contributing national programs (https://argo.ucsd.edu; https://www.ocean-ops.org). The derived data supporting the main quantitative findings are available from the corresponding authors upon reasonable request. The GC-3DEddy implementation is available at https://github.com/GestaltCogTeam/GC-3DEddy.

# Supplementary Materials

Supplementary Text, Figs. S1 to S2 and Tables S1 to S3.

# Supplementary Materials for

## Satellite-based high-resolution 3D reconstruction and forecasting of oceanic mesoscale eddies with a large autoregressive model

Bin Xu *et al.*

*Corresponding authors. Email: Zhiwei Zhang, zzw330@ouc.edu.cn; Fei Wang, wangfei@ict.ac.cn

**This PDF file includes:**

Supplementary Text
Figs. S1 to S2
Tables S1 to S3

# Supplementary Text

## Datasets

Satellite inputs (Table S1) comprise sea surface height (SSH), sea surface temperature (SST), sea surface salinity (SSS) and sea surface wind (SSW). SSW consists of the zonal and meridional surface wind components (SSWU and SSWV). Latitude and longitude provide location information. Together, these variables describe the surface conditions used to infer 3D eddy temperature and salinity.

All satellite products are bilinearly interpolated to the GLORYS12V1 grid (0.083° × 0.083°). The two wind components are normalized separately. Each variable is min–max normalized to [−1, 1] using its global minimum and maximum:

$$\boldsymbol{observations_{norm} = 2 \times \frac{observations - min}{max - min} - 1}. \tag{S1}$$

GLORYS12V1 provides 3D temperature, salinity and current fields on 50 vertical levels. We select the following 25 levels, spanning 0.49–902.33 m, as the model’s vertical grid: 0.49 m, 2.65 m, 5.08 m, 7.93 m, 11.41 m, 15.81 m, 21.60 m, 29.44 m, 40.34 m, 55.76 m, 77.85 m, 92.32 m, 109.73 m, 130.67 m, 155.85 m, 186.13 m, 222.48 m, 266.04 m, 318.13 m, 380.21 m, 453.94 m, 541.09 m, 643.57 m, 763.33 m and 902.33 m.

Within the primary study domain—the South China Sea and northwestern Pacific (0°–30°N, 100°–150°E)—we extract localized GLORYS12V1 $3^\circ \times 3^\circ$ samples for 2010–2021. We use the daily delayed-time Mesoscale Eddy Trajectory Atlas Product (version 3.1, https://aviso.altimetry.fr) to determine whether an eddy center lies within each grid cell. Sampling targets a balanced representation of anticyclonic eddies (AEs), cyclonic eddies (CEs) and non-eddy regions.

Reanalysis variables are normalized using the same procedure. Temperature and salinity use minima and maxima computed jointly with SST and SSS, respectively. Missing values in subsurface reanalysis fields are set to zero.

## GC-3DEddy

In the first stage, a multi-scale VQVAE is pretrained on high-resolution temperature and salinity fields derived from GLORYS12V1. It compresses each 3D field into a discrete latent space. Let $X \in \mathbb{R}^{H \times W \times D}$ represent the 3D temperature (or salinity) structure of an ocean eddy, where $H, W, D$ denote the height, width and depth dimensions, respectively. The encoding and quantization steps are as follows:

**Feature extraction.** The encoder extracts a feature map $F \in \mathbb{R}^{H' \times W' \times C}$ from the input $X$, capturing spatial dependencies within the 3D field.

**Multi-scale quantization.** The feature map $F$ is down-interpolated to a set of multi-scale feature maps $R = \{r^k\}_{k=1}^{K}$ with progressively increasing resolutions $(H^k, W^k, C)$, where $K$ is the number of scales and $H^K = H', W^K = W'$. The quantizer $Q$ uses a learnable $C$-dimensional codebook containing $V$ vectors to map each feature map $r^k$ to discrete token maps $Z^k \in \mathbb{Z}^{H^k \times W^k}$; $\mathbb{Z}$ denotes the set of integer codebook indices. Quantization is defined as

$$\boldsymbol{Z_{i,j}^k = Q\left(r_{i,j}^k\right) = \underset{v \in [V]}{arg\,min} \left\| r_{i,j}^k - codebook(v) \right\|_2}, \tag{S2}$$

where $Q$ assigns each feature $r_{i,j}^k$ in $r^k$ to the nearest codebook vector, and $codebook(v)$ denotes lookup of the $v$-th vector in the codebook.

**Residual design.** To preserve spatial locality and improve reconstruction, we use the residual design from VAR. The approximated feature map $\hat{r}^k$, obtained through $codebook(Z^k)$, is up-interpolated to the original feature resolution. The residual is then carried into the next down-interpolation to obtain $r^{k+1}$, updating the feature map $F$ as follows:

$$\boldsymbol{F = F - \phi_k\left(interpolate(\hat{r}^k, H', W')\right)}, \tag{S3}$$

where $\phi_k$ is a convolutional layer that reduces interpolation-related information loss.

The feature maps $R$ are approximated by $\hat{R} = \{\hat{r}^k\}_{k=1}^{K}$, obtained by looking up all token maps $\{Z^k\}_{k=1}^{K}$ in the codebook. The decoder reconstructs the 3D field $\hat{X}$ from the aggregated feature map $\hat{F}$. Aggregation is defined as

$$\boldsymbol{\hat{F} = \sum_{k=1}^{K} \phi_k\left(interpolate(\hat{r}^k, H', W')\right)}. \tag{S4}$$

The VQVAE training objective is given by

$$\mathcal{L}_{VQVAE} = \left\| X - \hat{X} \right\|_2 + \sum_{k=1}^{K} \left\| sg(r^k) - \hat{r}^k \right\|_2 + \beta \sum_{k=1}^{K} \left\| r^k - sg(\hat{r}^k) \right\|_2 , \tag{S5}$$

where $\beta$ weights the commitment loss and $sg(\cdot)$ denotes the stop-gradient operation.

In the second stage, an autoregressive Transformer operates in the VQVAE latent space to predict multi-scale token maps. Conditioned on previous time steps and coarser scales, it reconstructs the initial 3D temperature or salinity field and forecasts its subsequent evolution.

To examine scalability, we train six configurations with different depths and parameter counts (Table S2). The autoregressive Transformer is optimized with AdamW using the hyperparameters in Table S3.

## Verification metrics

We evaluate reconstructed and forecast fields using two metrics:

Root-mean-square error (RMSE) quantifies the magnitude of differences between predicted and reference temperature or salinity values:

$$RMSE = \sqrt{\frac{1}{N} \sum_{i=1}^{N} \left( X_i - \hat{X}_i \right)^2}, \tag{S6}$$

where $N$ is the number of data points, $X_i$ is the observed or reference value, and $\hat{X}_i$ is the predicted value. Lower RMSE indicates smaller errors.

Correlation coefficient (CC) measures the linear association between predicted and reference values:

$$CC = \frac{\sum_{i=1}^{N} (X_i - \bar{X}) \left( \hat{X}_i - \bar{\hat{X}} \right)}{\sqrt{\sum_{i=1}^{N} (X_i - \bar{X})^2 \left( \hat{X}_i - \bar{\hat{X}} \right)^2}}, \tag{S7}$$

where $\bar{X}$ and $\bar{\hat{X}}$ are the means of the reference and predicted values, respectively. Values closer to 1 indicate stronger positive linear relationships.

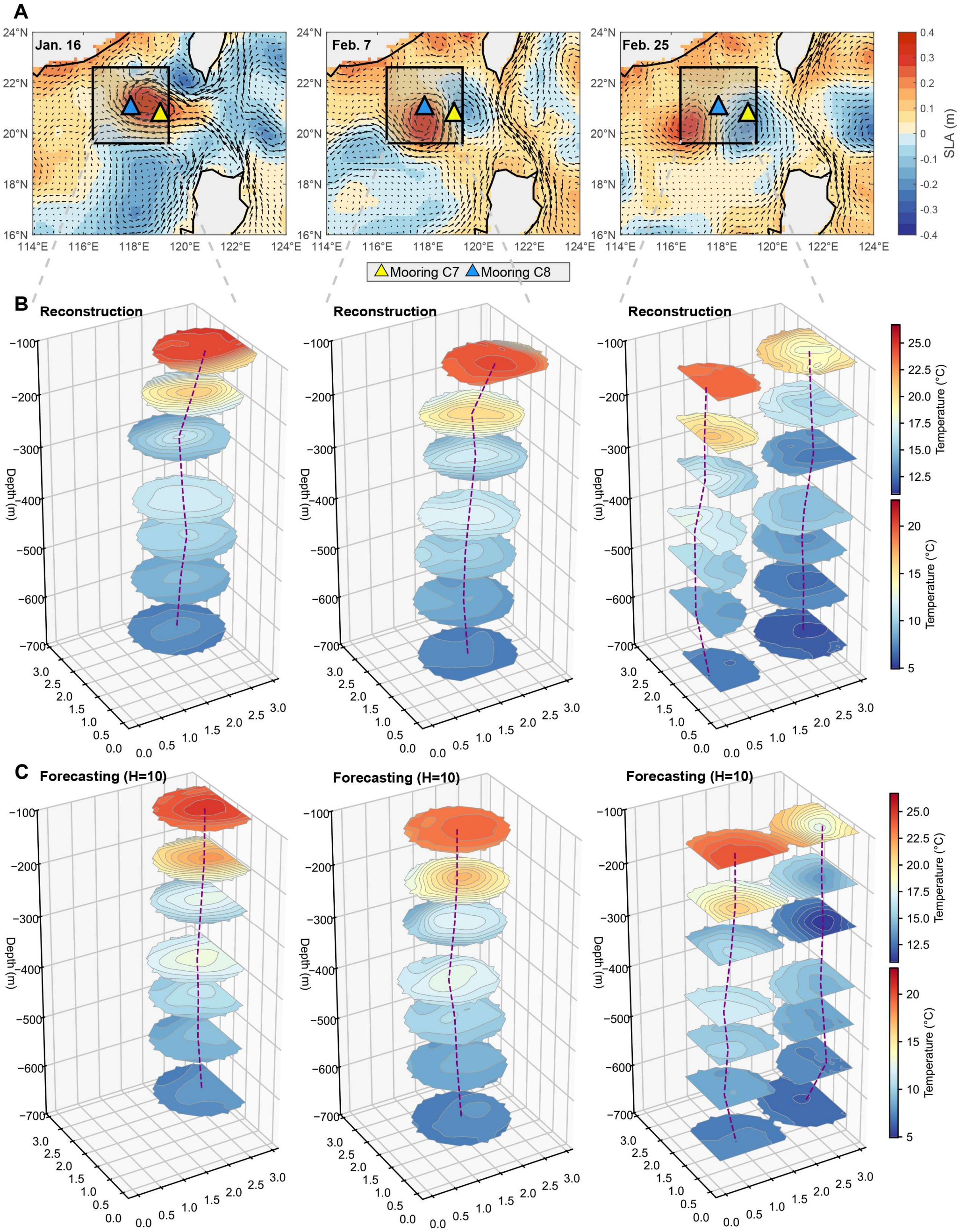

**Fig. S1. Reconstructed and forecast 3D structures of the mesoscale eddy pair at mooring C8.** The panels illustrate the coherence of the predicted eddy structures across reconstruction and forecasting.

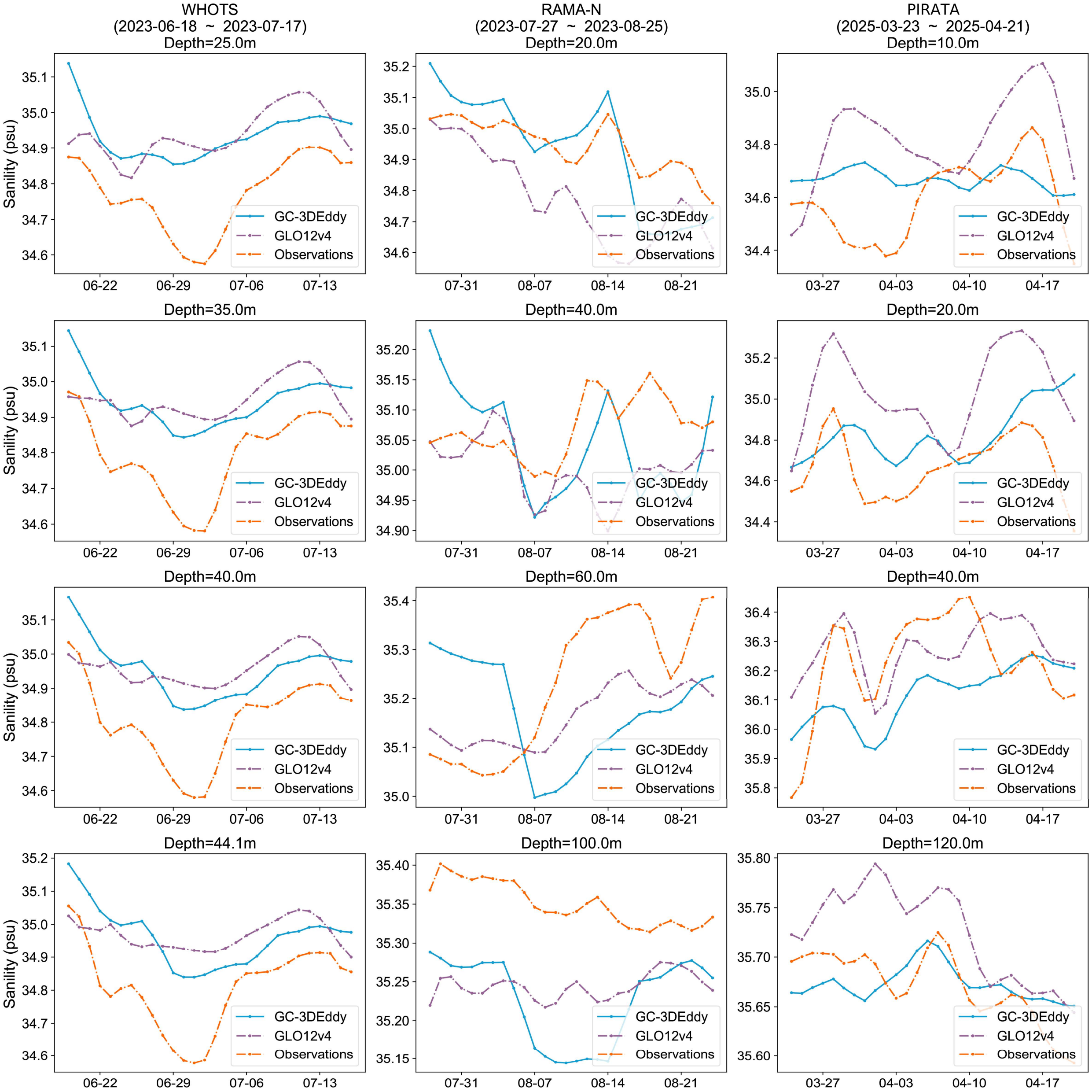

**Fig. S2. Depth-dependent salinity forecasts from GC-3DEddy and GLO12v4 at WHOTS, RAMA-N and PIRATA.**

**Table S1. Satellite observations**

| Dataset | Period | Temporal resolution | Spatial resolution | DOI |
| --- | --- | --- | --- | --- |
| **SSH** | 2010–2021 | Daily | 0.125° × 0.125° | https://doi.org/10.48670/moi-00148 |
| **SST** | | | 0.05° × 0.05° | https://doi.org/10.48670/moi-00168 |
| **SSS** | | | 0.125° × 0.125° | https://doi.org/10.48670/moi-00051 |
| **SSW** | | | 0.25° × 0.25° | https://doi.org/10.24381/cds.adbb2d47 |

**Table S2. Transformer configurations**

| Num_layers | Num_heads | Hidden_size | Parameters |
| --- | --- | --- | --- |
| 4 | 4 | 256 | 10M |
| 8 | 8 | 512 | 50M |
| 12 | 12 | 768 | 140M |
| 16 | 16 | 1024 | 320M |
| 20 | 20 | 1280 | 0.62B |
| 24 | 24 | 1536 | 1B |

**Table S3. Optimizer hyperparameters**

| **Hyperparameters** | **Values** |
| --- | --- |
| Base learning rate | 1e-4 |
| AdamW config | $\beta_1 = 0.9, \beta_2 = 0.95, decay = 0.05$ |
| Batch size | 32–2048 |
| Training epochs | 200–1000 |